\documentclass[10pt,conference]{IEEEtran}
\IEEEoverridecommandlockouts
\usepackage{cite}
\usepackage{amsmath,amssymb,amsfonts}
\usepackage{algorithmic}
\usepackage{graphicx}
\usepackage{textcomp}
\usepackage{xcolor}
\usepackage[hyphens]{url}
\usepackage{fancyhdr}
\usepackage{hyperref}

\newcommand{\hpcayear}{2027}

\newcommand{\dsnsubmissionnumber}{1059}
\newcommand{\hpcacameraready}{}

\usepackage{xcolor} 
\usepackage[utf8]{inputenc}
\usepackage[normalem]{ulem}
\usepackage{xcolor}
\usepackage{listings}
\usepackage{amsmath}
\usepackage{array}
\usepackage{multirow}
\usepackage{multicol}
\usepackage{tcolorbox}

\usepackage{booktabs}
\usepackage{tabularx}
\usetikzlibrary{matrix,arrows.meta,calc}
\usepackage{standalone}
\usepackage{tikz}
\usetikzlibrary{decorations.pathreplacing,arrows.meta}
\usepackage{pifont}   

\usepackage{xcolor, listings, amsmath, adjustbox}
\usepackage[capitalize,noabbrev]{cleveref}
\usepackage{tikz}
\usetikzlibrary{arrows.meta, positioning, calc, backgrounds, fit}

\newif\ifdraft 
\drafttrue

\newcommand{\revision}[1]{\ifdraft{\textcolor{red}{#1}}\else\expandafter\ignorespaces\fi} 

\newcommand{\vincentdel}[1]{}

\definecolor{globlue}{RGB}{44, 85, 124}
\definecolor{pargreen}{RGB}{76, 133, 117}

\newcommand{\observation}[2]{
\begin{tcolorbox}[colback=black!5!white, colframe=white!20!black, width=\linewidth, arc=6pt, left=1.0mm, right=1.0mm, top=1.0mm, bottom=1.0mm, boxsep=0.5mm, auto outer arc, boxrule=0.3mm, title=\textit{Observation #1}]
#2
\end{tcolorbox}
}

\newenvironment{modelingrequirement}[1]
{\begin{tcolorbox}[colback=black!5!white, colframe=white!20!black, width=\linewidth, arc=6pt, left=1.0mm, right=1.0mm, top=1.0mm, bottom=1.0mm, boxsep=0.5mm, auto outer arc, boxrule=0.3mm, title=\textit{Modeling Requirement #1}]}
{\end{tcolorbox}}

\newcommand{\mult}[0]{\cdot}
 \renewcommand{\paragraph}[1]{\vspace{5pt}\noindent\textbf{#1}\quad}

\usepackage[varqu,scaled=0.95]{zi4}   
\ifdefined\pdfmapfile
  \pdfmapfile{+zi4.map}
\fi
\usepackage{listings}
\usepackage{xcolor}
\definecolor{tempC}{HTML}{1F5FAD}   
\definecolor{spatC}{HTML}{8A2BE2}   
\definecolor{cmtC}{HTML}{6B6B6B}
\lstdefinestyle{loopnest}{
  basicstyle=\ttfamily\footnotesize,
  mathescape=true,
  keywords={for},            keywordstyle=\color{tempC}\bfseries,
  keywords=[2]{parallel_for}, keywordstyle=[2]\color{spatC}\bfseries,
  keywords=[3]{in},          keywordstyle=[3]\bfseries,
  comment=[l]{//},           commentstyle=\color{cmtC}\itshape,
  frame=tb, framerule=0.6pt,
  numbers=left, numberstyle=\tiny\color{cmtC}, numbersep=4pt, xleftmargin=1.2em,
  columns=fullflexible, keepspaces=true,
  aboveskip=2pt, belowskip=2pt,
}

\author{
  \ifdefined\hpcacameraready
    \IEEEauthorblockN{Anubhav Bhatla\IEEEauthorrefmark{1},
      Vincent Quentin Ulitzsch\IEEEauthorrefmark{1},
      Peter W. Deutsch\IEEEauthorrefmark{1},
      Sudhanva Gurumurthi\IEEEauthorrefmark{2}, \\
      Vilas Sridharan\IEEEauthorrefmark{2},
      Joel S. Emer\IEEEauthorrefmark{1},
      Mengjia Yan\IEEEauthorrefmark{1}}
    \IEEEauthorblockA{\IEEEauthorrefmark{1}MIT, Cambridge, MA, USA \qquad
      \IEEEauthorrefmark{2}AMD, Austin, TX and Boston, MA, USA \\
      \{abhatla9, viniul, pwd, mengjiay\}@mit.edu, emer@csail.mit.edu \\
      \{Sudhanva.Gurumurthi, Vilas.Sridharan\}@amd.com}
    
  \else
    \IEEEauthorblockN{\normalsize{DSN \hpcayear{} Submission
      \textbf{\#\dsnsubmissionnumber{}}} \\
      \IEEEauthorblockA{
        (Regular Paper)
      }
    }
  \fi
}

\fancypagestyle{camerareadyfirstpage}{%
  \fancyhead{}
  
  \fancyhead[C]{
    \ifdefined\aeopen
    \parbox[][12mm][t]{13.5cm}{\hpcayear{} IEEE International Symposium on High-Performance Computer Architecture (HPCA)}    
    \else
      \ifdefined\aereviewed
      \parbox[][12mm][t]{13.5cm}{\hpcayear{} IEEE International Symposium on High-Performance Computer Architecture (HPCA)}
      \else
      \ifdefined\aereproduced
      \parbox[][12mm][t]{13.5cm}{\hpcayear{} IEEE International Symposium on High-Performance Computer Architecture (HPCA)}
      \else
      \parbox[][0mm][t]{13.5cm}{\hpcayear{} IEEE International Symposium on High-Performance Computer Architecture (HPCA)}
    \fi 
    \fi 
    \fi 
    \ifdefined\aeopen 
      \includegraphics[width=12mm,height=12mm]{ae-badges/open-research-objects.pdf}
    \fi 
    \ifdefined\aereviewed
      \includegraphics[width=12mm,height=12mm]{ae-badges/research-objects-reviewed.pdf}
    \fi 
    \ifdefined\aereproduced
      \includegraphics[width=12mm,height=12mm]{ae-badges/results-reproduced.pdf}
    \fi
  }
  \fancyfoot[C]{}
}
\ifdefined\hpcacameraready 
\else
\fi

\ifdefined\eaopen

\fi

\newcommand{\name}{ENDURE}
\newcommand{\frameworkname}{\name}

\newcommand{\detector}{training-anomaly detector}
\newcommand{\detectors}{training-anomaly detectors}
\newcommand{\Detectors}{Training-anomaly detectors}

\newcommand{\trainingsignalsymbol}{\ensuremath{S_t}}
\newcommand{\thresholdsymbol}{\ensuremath{\tau}}

\newcommand{\Nmodels}{3}            

\newcommand{\Npoolbase}{4}
\newcommand{\Npoolmistuned}{15}
\newcommand{\Npoolper}{\the\numexpr\Npoolbase+\Npoolmistuned\relax}
\newcommand{\Npooltotal}{\the\numexpr\Nmodels*\Npoolper\relax}

\newcommand{\Nsilent}{12}

\newcommand{\Nsilentsmall}{12}
\newcommand{\Nsilentlarge}{5}
\newcommand{\Nsilentgpt}{4}

\newcommand{\Nvalarms}{3}                  
\newcommand{\Nvalruns}{\the\numexpr\Nvalarms*\Nsilent\relax}
\newcommand{\Nplacearms}{2}                
\newcommand{\Nplaceruns}{\the\numexpr\Nplacearms*\Nsilent\relax}

\newcommand{\Nsilentall}{\the\numexpr\Nsilentsmall+\Nsilentlarge+\Nsilentgpt\relax}

\title{Intermittent Hardware Faults in ML Training: Modeling Fidelity and Detection Gaps}

\begin{document}











\maketitle

\begin{abstract}

Recent hyperscaler reports identify intermittent hardware faults as a growing threat to machine learning training. 
Understanding their impact requires full training runs, but gate-level simulation is prohibitively slow. 
Prior studies therefore use software injection with simplifying assumptions about error placement, values, and timing.

We present \name{}, a framework for faithful software injection that preserves these aspects through reverse binding, netlist-derived, operand-keyed tables, and intermittent activation. 
Modeling three Transformer architectures on processing element arrays, we identify two gaps in training-anomaly detectors, which flag excursions in training signals: faults can harm model quality without triggering them (\emph{damaged but undetected} runs), or cause substantial damage before detection (\emph{late detection}).
Prior simplifications distort these findings: sampled error values make faults appear detectable, while random placement hides them.
We propose a fingerprint detector that leverages recurring spatial error patterns of a localized defect. It catches faults prior detectors miss and helps localize them.

\end{abstract}


\section{Introduction}
\label{sec:intro}


Hardware faults cause miscomputations and system crashes, affecting a broad range of datacenter applications, including machine learning (ML)~\cite{pindrop, sevi, george2025silent, pvf, vallin2025silent, ma_understanding}.
For example, hyperscalers such as Google~\cite{mitra2025silentdatacorruption10x, coresthatdontcount}, Meta~\cite{pindrop}, and Alibaba~\cite{alibaba} have reported that a significant number of their machines experience hardware failures, affecting application and service reliability and requiring substantial engineering effort to diagnose and mitigate.
These faults are particularly concerning for ML training, where foundation models run across many machines for weeks and errors can propagate through subsequent training updates~\cite{george2025silent,deepseek,bytedance}.

\subsection{Scope: Intermittent Faults in ML Training}
In this paper, we study how intermittent faults from marginal defects affect ML training on processing element (PE) array accelerators, such as TPUs.
On the hardware side, we focus on marginal defects.
A marginal defect is a physical defect caused by manufacturing variations~\cite{amdBlog, meixner_screening_2023, 10529392} (details in \Cref{sec:faultmodel}), and recent industry reports identify such defects as a major source of silent data corruption in modern processors~\cite{10616056, dixit2021silent, pindrop, alibaba, george2025silent, deutsch2024delayavf, KarystinosDSN26}.
Such a defect is tied to a fixed circuit element, either a gate or a wire, and manifests as a fault only under specific conditions, thus affecting only part of an application's execution.

On the application side, we focus on Transformer training, the representative ML training workload.
We further study the effectiveness of widely adopted mitigations based on \detectors{}~\cite{10173972, understandingtraining, tuberlin}, which monitor training signals and trigger recovery when they deviate from fault-free behavior.
These detectors assume that faults severe enough to degrade the final model produce visible anomalies, such as loss spikes, while smaller perturbations are absorbed by training.

Our study asks the following research questions.
\begin{enumerate}
    \item How do intermittent faults affect ML training? How often, and how much, do they degrade model quality?
    \item How effective are existing \detectors{} at detecting quality degradation due to hardware faults? Is there a better way to design detectors?
\end{enumerate}

\subsection{Motivation: High-Fidelity Software Error Injection}
A widely adopted approach to studying hardware faults is software-level error injection, because RTL-level simulation is prohibitively slow for full application runs, especially ML training.
This approach requires mapping the hardware fault model to the software level.
ML training is dominated by matrix multiplications (GEMMs), each consisting of many multiply-and-accumulate (MAC) operations.
A common practice is to derive an error pattern for MAC outputs from a hardware fault model~\cite{Fidelity-he} and then inject it during a training run~\cite{tuberlin, yu_exploring_2025, llmprism}.
Importantly, the fidelity of this translation, i.e., how closely the injected errors match those produced by the actual hardware fault, determines whether the observed training outcomes reflect real fault behavior.

We observe two critical gaps in the hardware-to-software translation in prior works on ML training.
These gaps lead software error injection to produce misleading outcomes and imprecise assessments of \detectors{}.

The first gap lies in determining how an RTL-level fault changes the result of a MAC operation.
We show that the error in the MAC output, as obtained from RTL simulation, depends on the input operand values.
However, prior work overlooks this dependence, and instead randomly samples error patterns or injects bit flips into MAC outputs~\cite{tuberlin, yu_exploring_2025, pvf, llmprism}.

The second gap lies in determining which MAC operations a fault at a fixed hardware site can affect.
Given the dataflow and tiling of a GEMM, the MAC operations are statically bound to PEs, so a defective PE corrupts the same tensor positions repeatedly, reinforcing its errors over training.
However, prior work also ignores this correlation between fault location and tensor computation, and instead injects errors at randomly sampled tensor positions~\cite{pvf, yu_exploring_2025}.

In both cases, because software error injection does not capture how errors spread and accumulate during training, the resulting training outcomes deviate from those of the actual fault, hiding important phenomena.

\subsection{This Paper}
To answer the two research questions, we design a high-fidelity software error injection framework called \name{}.

\paragraph{The \name{} framework.}
\name{} addresses the two gaps in translating hardware faults into software-level errors.
Given a GEMM, an accelerator configuration, and a fault specification, it identifies the MAC operations exposed while the fault is active and applies operand-dependent product errors.
To identify the MACs bound to a defective PE, \name{} derives a reverse binding that converts PE coordinates and a time step into the iteration-space coordinates of a MAC.
To obtain the numerical errors, \name{} simulates the defective component offline and stores the error patterns produced by different operand pairs in a lookup table (LUT).
During training, table lookups reproduce these operand-dependent errors without netlist simulation in the training loop.


\paragraph{Discovering Detection Gaps}
Using \name{}, we find that existing \detectors{} both miss damaging faults and detect others only after substantial damage.
Across dense and mixture-of-experts Transformer models, 19\% of damaged runs in our campaigns finish without triggering the studied \detectors{}.
Lowering thresholds to catch these runs also flags fault-free training.
Other runs trigger an alarm only after substantial model damage has accumulated.
For these late-detected runs, moving training to healthy hardware at the first alarm does not restore baseline model quality within the original training budget.

\paragraph{Impact of modeling fidelity.}
Our comparisons show that simplifying the hardware-to-software translation changes conclusions about both training damage and detector effectiveness.
Operand-agnostic sampling can turn a damaged but undetected run into a divergent run, making the fault appear detectable.
Random error placement can have the opposite effect on detection: it weakens signals produced by hardware-mapped errors, leaving substantial damage undetected.

\paragraph{New Detection Mechanism Exploiting Hardware Mapping}
Static hardware mapping creates recurring spatial patterns that provide a detection opportunity.
We propose a \emph{fingerprint detector} that groups AdamW's second-moment statistics using the hardware binding and tests for concentration across these groups.
Pooling the set of affected tensor coordinates exposes patterns that individual-value bounds and global norms can miss.
The detector identifies faults missed by existing \detectors{} and provides partial PE localization using optimizer state already maintained by training.

\noindent \textbf{Key Insights and Contributions.}
\begin{enumerate}
    \item \textbf{\name{}:}
    A framework for reproducing gate-level intermittent fault
    effects in full training runs.
    \item \textbf{Detection gaps and fidelity:} 
    Evidence of missed and late detection, and how modeling approximations change the observed outcomes.
    \item \textbf{Fingerprint detection:}
    A binding-aware detector that identifies previously missed faults and localizes the affected PE location.
\end{enumerate}

\noindent \name{} will be released as open source.

\section{Background}\label{sec:background}

Studying intermittent faults during ML training requires connecting hardware behavior to numerical errors and their effects on training.
We first review GEMM execution on PE arrays and its role in Transformer training, then introduce fault terminology and existing protection mechanisms, including \detectors{}.

\subsection{GEMMs, PE Arrays, Loopnests, and Floating Point Errors}
\label{sec:pearray_background}

\paragraph{GEMMs.}
A general matrix multiplication (GEMM) computes $C = A \mult B$,
where $A \in \mathbb{R}^{M \times K}$,
$B \in \mathbb{R}^{K \times N}$, and
$C \in \mathbb{R}^{M \times N}$.
We refer to $A$, $B$, and $C$ as the GEMM's
\emph{operand tensors}.
A \emph{point} in a tensor is identified by its
\emph{coordinates}, one per dimension.
The GEMM consists of $M \times K \times N$
\emph{multiply-and-accumulate} (MAC) computations,
each of the form $C[m,n] \mathrel{+}= A[m,k] \mult B[k,n]$.
The coordinates $(m,k,n)$ of each MAC identify the row of $A$,
the reduction index, and the column of $B$, respectively.
The set of all valid MAC coordinates forms the GEMM's
\emph{iteration space}.



\begin{figure}[]
    \centering
    \resizebox{\linewidth}{!}{\begin{tikzpicture}[
  x=1cm,y=.80cm,font={\fontsize{7}{8}\selectfont},
  cell/.style={draw=black!65,fill=white,minimum width=1.32cm,
    minimum height=.54cm,inner sep=1pt,align=center},
  memory/.style={draw=black!55,fill=black!7,rounded corners=2pt},
  flow/.style={-{Latex[length=3pt]},draw=black!70},
  dim/.style={{Latex[length=3pt]}-{Latex[length=3pt]},draw=black!60},
  delay/.style={draw=black!65,fill=black!22}
]
\draw[memory] (-.85,.48) rectangle (.85,-2.53);
\node[below] at (0,-2.54) {Input SRAM};

\foreach \row in {0,1,2} {
  \node[cell] (a\row) at (0,-\row) {$A[\ldots][\row]$};
  \foreach \col in {0,1,2} {
    \node[cell] (pe\row\col) at (2.35+1.65*\col,-\row)
      {\textbf{PE(\row,\col)}\\$B[\row][\col]$};
  }
  \draw[flow] (a\row.east) -- (pe\row0.west);
  \draw[flow] (pe\row0.east) -- (pe\row1.west);
  \draw[flow] (pe\row1.east) -- (pe\row2.west);
}

\draw[dim] (1.69,.68) -- node[above] {$P_Y$} (6.31,.68);
\draw[dim] (6.54,.32) -- node[right] {$P_X$} (6.54,-2.32);

\draw[memory] (1.69,-2.99) rectangle (6.31,-3.36);
\node at (4,-3.175) {Accumulator};

\draw[memory] (1.48,-3.70) rectangle (6.52,-4.40);
\node[align=right,anchor=east] at (1.42,-4.05)
  {Accumulation\\SRAM};

\foreach \col in {0,1,2} {
  \draw[flow] (pe0\col.south) -- (pe1\col.north);
  \draw[flow] (pe1\col.south) -- (pe2\col.north);
  \draw[flow] (pe2\col.south) -- (2.35+1.65*\col,-2.99);
  \node[cell,minimum height=.36cm] (c\col)
    at (2.35+1.65*\col,-4.05) {$C[\ldots][\col]$};
  \draw[dim] (2.35+1.65*\col,-3.36) -- (c\col.north);
}

\foreach \x/\y in {1.18/-1,1.12/-2,1.24/-2}
  \draw[delay] (\x-.06,\y-.17) rectangle (\x+.06,\y+.17);

\foreach \x/\y in {2.35/-2.62,2.35/-2.74,4/-2.68}
  \draw[delay] (\x-.22,\y-.06) rectangle (\x+.22,\y+.06);
\end{tikzpicture}}
    \caption{Computing $C=A \mult B$ on weight-stationary PE array.}
    \label{fig:systolic-array-ws}
\end{figure}
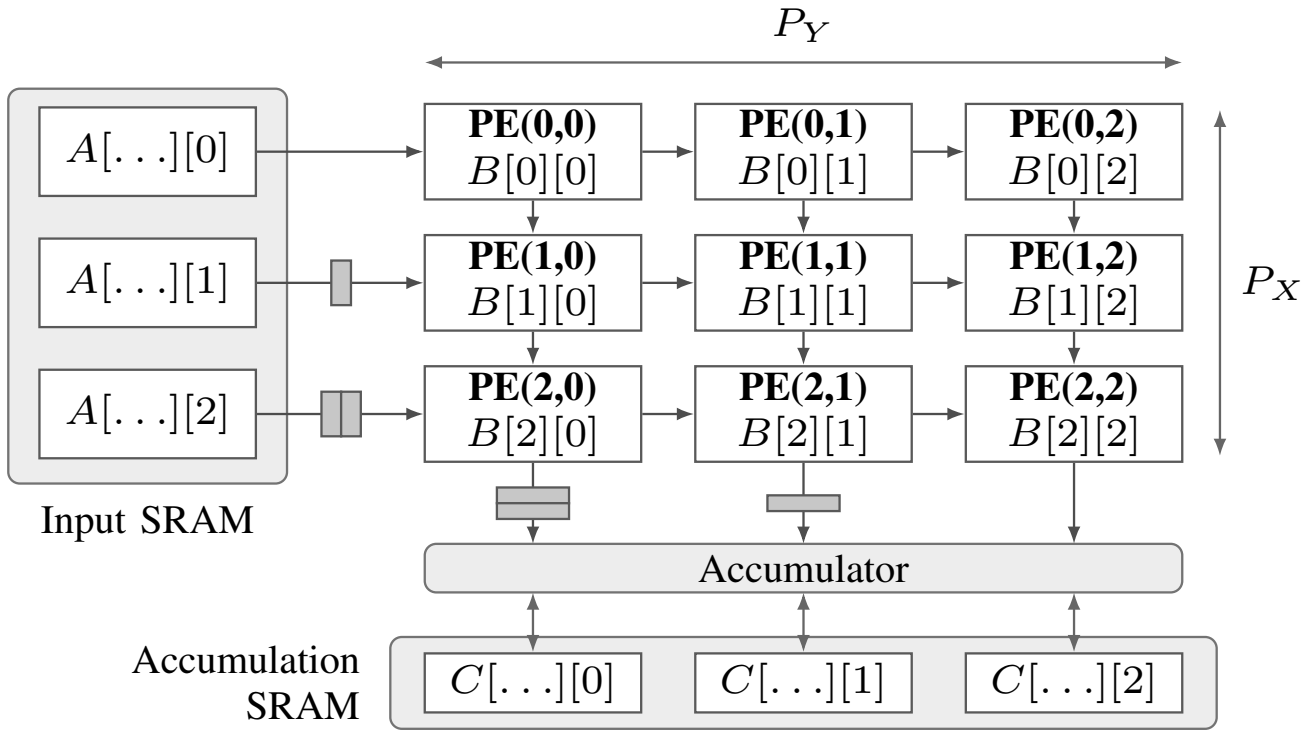

\paragraph{PE Arrays.} Processing Element (PE) arrays accelerate GEMMs using $P_X \times P_Y$ PEs, each performing distinct MAC operations over the GEMM's duration.
The array's \textit{mapping} places and schedules every point of the iteration space across PEs in space and time~\cite{sze2020efficient}, and comprises the following.
(1) The \textit{dataflow} describes the movement of tensor points across the array, including which tensor points stream and which remain stationary.
(2) The \textit{data tile sizes} describe how many points a structure holds at a time.
For instance, in \cref{fig:systolic-array-ws}, if the tensor $B$ were larger than the array, it must be tiled to fit.
(3) The \textit{binding} describes the exact assignment of each iteration-space point to a particular PE at a particular time. 
\cref{fig:systolic-array-ws} illustrates a weight-stationary dataflow: $B$ is preloaded, $A$ streams in from the left, and partial sums of $C$ flow downward. 
Crucially, for a fixed mapping the binding is \emph{static}: every execution of the GEMM, e.g., at each training step, assigns the same tensor coordinates to the same PE.



\paragraph{Loopnests.}
The \textit{loopnest} representation is widely used to describe a PE array's mapping~\cite{timeloop}.
Loop ordering describes the dataflow, while loop bounds define the tile sizes.
The loopnest does not explicitly specify the binding of operations to hardware; we assume a direct assignment of spatial loop indices to PE coordinates.
A concrete GEMM loopnest is presented in \cref{sec:reverse-binding}.

\paragraph{Floating Point Errors}
Modern training predominantly uses bfloat16 (BF16), a 16-bit format with a 1-bit sign, 8-bit exponent, and 7-bit mantissa, retaining FP32's dynamic range at half the width. 

The impact of a bit-level perturbation depends on the field it lands in: a sign flip inverts the value, a mantissa flip perturbs it by at most ${\sim}50\%$, and an exponent flip can scale it by up to $2^{128}$ or produce NaN/INF, directly through the all-ones encoding or through downstream overflow. 


\subsection{Transformers}
\label{sec:transformers}
Transformers stack blocks of self-attention and Feed-Forward Network (FFN) sublayers~\cite{vaswani2017attention}. 
Nearly all of the training time is spent in GEMMs~\cite{ATTNChecker}.
For every block, GEMMs are used for the attention projections ($Q$, $K$, $V$, and the output), the attention scores and their product with the values, and the two FFN matrices.
The backward pass adds corresponding GEMMs for weight and activation gradients. 

In a dense Transformer these GEMM shapes are fixed by the model configuration. 
In contrast, a Mixture-of-Experts (MoE) layer routes each token to a small number of expert FFNs~\cite{deepseek}, so an expert's GEMMs cover only its routed tokens and their shapes vary with the routing.

\subsection{Hardware Faults, Errors, and Remediation}
\label{sec:priorlimitaions}

We follow standard terminology in architectural resiliency research~\cite{avf}.
A fault is an undesired change in hardware behavior.
Faults may be \emph{transient} (manifesting once), \emph{intermittent} (manifesting occasionally), or \emph{permanent} (manifesting always).
Transient faults are often associated with particle strikes~\cite{baumann2005radiation,petersen2013single}, whereas intermittent and permanent faults typically arise from an underlying defect, circuit aging, or unstable operating conditions~\cite{10616056}.


A fault can produce one or more errors, causing a stored or computed value to be incorrect.
When an erroneous value propagates to program-visible state without being detected, it constitutes a \emph{silent data corruption} (SDC)~\cite{pindrop,alibaba}.
The numerical effect of an error can be modeled at different levels of abstraction.
At the gate level, the standard abstraction from manufacturing test is the \emph{stuck-at} model, which forces a single gate output to logic 0 or 1.
Stuck-at coverage remains a standard proxy for coverage of real defects~\cite{mccluskey2000}.



\subsection{Detecting and Recovering from Faults During ML-Training}
\label{sec:detectors_background}

We group protections against hardware faults during ML training into three categories: redundancy-based protection, fault-site mitigations, and training-anomaly detection.

\paragraph{Redundancy and fault-site mitigations.} \label{sec:redundancy}
Hardware protection includes ECC, parity~\cite{slayman2005cache,yoon2010virtualized}, residue coding~\cite{lipetz2011self,mukherjee2011architecture}, and replication~\cite{fortalesa,vadlamani2010multicore,teifel2009self}.
At the software level, Algorithm-Based Fault Tolerance (ABFT)~\cite{abft} and Transformer-specific checks~\cite{ATTNChecker} add redundant computations.
These approaches incur storage, compute, or hardware overhead.
Fault-site mitigations identify defective PEs through testing or detect timing errors at runtime with Razor-style circuits~\cite{zhang2018thundervolt}. For defective PEs, these schemes suppress affected values~\cite{zhang2018analyzingmitigatingimpactpermanent} or reconfigure the array to bypass the defective hardware~\cite{fortalesa}.

\paragraph{Training-anomaly detection.}
We focus on training-anomaly detectors because they use signals already monitored during training and incur little overhead. These detectors trigger recovery when a monitored signal crosses a threshold.
Such monitoring is already routine in large-scale training~\cite{optlogbook,bytedance}. 
\Detectors{} use these existing signals with the premise that a harmful fault produces a visible anomaly in a monitored signal. 
We describe the three published \detectors{} below and evaluate this premise in \cref{sec:detectfail}. 

He and Li~\cite{10173972} monitor training loss and flag an unusually large increase relative to the training run's established loss trajectory.

He et al.~\cite{understandingtraining} monitor optimizer-state values, flagging a step when they exceed a configurable bound. The same idea applies to monitoring the gradient norm.

Altenbernd et al.~\cite{tuberlin} monitor the \textit{magnitude} of the optimizer (e.g., AdamW~\cite{adamw}) update.  Their work presents a bound for the AdamW optimizer. AdamW maintains exponential moving averages $m_t$ and $v_t$ of the gradient and its element-wise square, and updates each parameter $p$ at step $t$ by
\begin{equation}
U_{t,p}=\eta\,\frac{m_{t,p}}{\sqrt{v_{t,p}}+\epsilon},
\qquad
R_t=\max_{P\in\mathcal{P}}\Big(\tfrac{1}{|P|}\textstyle\sum_{p\in P}
U_{t,p}^{2}\Big)^{1/2}
\label{eq:adamw-update}
\end{equation}

where $R_t$ summarizes step $t$ as the largest root-mean-square update across parameter groups $\mathcal{P}$. A step is flagged when $\Delta R_t=|R_t-R_{t-1}|$ exceeds $\mu/\alpha$, where $\mu$ is the mean of $\Delta R_i$ over the first $t_w$ warm-up steps and $\alpha\in(0,1]$ the sensitivity (larger is more sensitive; the authors recommend
$\alpha=0.05$).

\newenvironment{coloredtext}[1]
  {\color{#1}}
  {}

\section{Hardware Fault Model for Intermittent Faults}
\label{sec:faultmodel}

This paper focuses on \emph{intermittent faults} caused by a \emph{marginal defect} in a circuit.
A marginal defect in a device is a physical defect that manifests as a fault only under specific \emph{process, voltage, and temperature} (PVT) conditions.
Such a defect can arise, for example, from manufacturing errors or circuit aging~\cite{deutsch2024delayavf}.

We assume marginal defects are
present in gates or wires of the target accelerator.
Since this marginal combination of conditions is unlikely to persist throughout workload execution, we model the effect of the defect as an intermittent fault, consistent with prior work~\cite{constantinescu2008}.

We describe an intermittent fault by its \emph{fault site}, \emph{fault effect}, and \emph{temporal activation}.

Every activation of the fault occurs at the \emph{fault site}, $s^\ast$, denoting the affected gate or wire in the accelerator's netlist.


While active, the fault can modify $s^\ast$'s bit value, e.g., flipping it or forcing it to 0 or 1.  This is described by the \emph{fault effect}. 


Lastly, we model \emph{temporal activation}, i.e., when and for how long a fault activates. 
The operating conditions under which a marginal defect manifests may hold for only a fraction of the workload's execution time.
Once those conditions arise, the fault may remain active for as long as the conditions persist.
We assume that each MAC operation that uses the affected component counts as one \emph{invocation} of that component.
We model activation with two parameters.
(1) The \emph{intermittency rate} $\rho\in[0,1]$ is the long-run fraction of invocations during which the fault is active.
(2) The \emph{mean burst length} $L$ is the average number of consecutive invocations for which the fault stays active once it activates.

\section{Motivation: The Hardware-to-Software Fault Modeling Gap}
\label{sec:motivation}


To study hardware faults during ML training, a series of prior studies use software-level error injection because gate-level simulation is prohibitively slow for full training runs~\cite{tuberlin,yu_exploring_2025,llmprism}.
This requires translating a hardware fault into software-level errors.
A faithful translation reproduces the errors that gate-level simulation would produce for the same fault.
An inaccurate translation can misrepresent both the fault's impact on training and the effectiveness of countermeasures.

We identify two gaps in how existing approaches translate hardware faults into software-level errors.
These gaps arise because the hardware-to-software translation is often either under-specified or deliberately approximated to make software fault injection practical, trading modeling fidelity for simulation efficiency.
Specifically, we identify two important sources of inaccuracy: (1) modeling the operand-dependent numerical effect of a hardware fault, and (2) preserving the correlation between a fixed hardware fault site and the corresponding tensor computations.

In practice, software injectors first derive an error pattern from an assumed hardware fault and then inject that pattern during a training run, for example by flipping a bit in a weight.
To illustrate these gaps, we consider a fault in the arithmetic datapath of a processing element (PE) in an accelerator's PE array.
Such a fault can change the results of the multiply-and-accumulate (MAC) operations that the PE performs during a GEMM in training.
To model a fault in the PE's multiplier, for example, we need to know what product it computes for a given pair of operands and which MACs execute on that PE while the fault is active.

\subsection{Gap 1: Modeling Operand-Dependent Numerical Errors}
\label{sec:errors}

The first gap is in determining how an RTL-level fault changes the results of MAC operations.
At the hardware level, a fault changes the bit value at a particular circuit element, for example, a gate inside a BF16 multiplier.
This change can propagate through the circuit and alter the arithmetic result at the circuit's output.
At the software level, by contrast, we reason about arithmetic operations on numerical values, such as the product of two BF16 operands.
The key hardware-to-software modeling question is therefore: \emph{given an active fault at a fixed fault site}, what numerical error, if any, appears at the circuit output?

The answer depends on both the fault site and the operands.
Different operands induce different internal bit values and error-propagation paths in the multiplier, so the same active fault can produce different output errors, or no output error at all.
For example, an error in an early stage of a multiplier may propagate through subsequent arithmetic and affect multiple bits of the final result.

Consider a fault in a BF16 multiplier that forces the most significant bit (MSB) of the product's exponent to zero.
BF16 uses an 8-bit exponent: $2.0$ has exponent bits \texttt{10000000} and a zero fraction, while $1.5$ has exponent bits \texttt{01111111} and a nonzero fraction.
The fault therefore changes a correct product of $2.0$ to $0$, but leaves $1.5$ unchanged because its exponent MSB is already zero.
The same active fault thus corrupts one multiplication while leaving another correct.




\paragraph{Imprecise Hardware-to-Software Translation.}
Several works~\cite{tuberlin,yu_exploring_2025,pvf} approximate such a hardware fault as a single bit flip at the output, which can lose this operand dependence.
In the example above, flipping the exponent MSB reproduces the $2.0\to0$ error.
However, applying the same flip to $1.5$ changes its exponent from \texttt{01111111} to \texttt{11111111}.
Together with its nonzero fraction, this produces NaN, although the actual fault leaves the multiplication correct.

LLM-PRISM~\cite{llmprism} takes a more hardware-informed approach: it pre-computes possible error patterns and then samples these patterns to derive output bit flips.
Like the bit-flip model, it does not capture the operand dependence.
A sampled pattern is applied regardless of whether the current operands would produce that output error under the active fault.
Depending on how the patterns are precomputed and sampled, the injected numerical errors can deviate substantially from those produced by the actual fault.
This deviation raises the question of whether such approximations change the conclusions drawn from fault injection.


\begin{modelingrequirement}{1}
Faithful software-level error injection must preserve the operand-dependent mapping from a fixed hardware fault site to its numerical output error.
\end{modelingrequirement}

We later show that mischaracterizing this mapping can lead to incorrect conclusions about model damage and whether existing \detectors{} identify damaging faults (\cref{sec:silentdeg,sec:eval:values}).

\subsection{Gap 2: Modeling Correlation between Fault Site and Tensor Computation}

The second gap is in determining which MAC operations can be affected by a fault at a fixed hardware site.
This requires accounting for both the accelerator's execution mapping and the fault's activation times.
At the hardware level, a defect is tied to a fixed hardware location, e.g., a gate in a specific PE of the accelerator.
At the software level, by contrast, a software-level error injection scheme operates on a sequence of tensor computations and decides which MAC operations to corrupt.
Recall from \Cref{sec:pearray_background} that each MAC in $C = A \mult B$ is uniquely identified by its iteration-space coordinates $(m, k, n)$.
The key hardware-to-software modeling question is therefore: \textit{given a fault site in hardware, which MACs $(m, k, n)$ experience an error?}

\begin{figure}[h]
  \centering
    \includegraphics[width=\columnwidth]{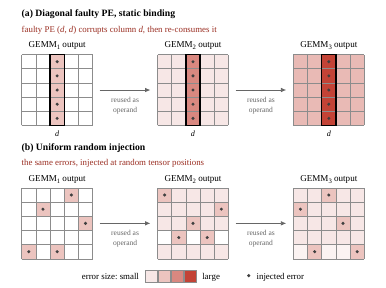}
  \caption{Error propagation across consecutive GEMMs on a weight-stationary PE array. (a)~A fixed defect in a faulty diagonal PE $(d,d)$ under the static binding. (b)~The same errors injected at uniformly random tensor positions.
  }
  \label{fig:localized_vs_random}
\end{figure}

The execution mapping determines which MACs use the defective
component.
Those executed while the fault is active are exposed to it, although circuit masking may leave their outputs unchanged.
\Cref{fig:localized_vs_random} compares how errors propagate across consecutive GEMMs under a fixed defect location with static binding versus software-level error injection at random tensor positions.

The example uses a weight-stationary dataflow, where each PE holds a fixed element of tensor $B$.
Elements of tensor $A$ stream horizontally across each PE row, and partial sums of tensor $C$ accumulate down each PE column.
Consider a faulty PE located on the diagonal at $(d,d)$.
In the first GEMM (GEMM$_1$), one element from every row of $A$ streams through the faulty PE, and its faulty products accumulate into the partial sums flowing down PE column $d$, potentially corrupting every element in column $d$ of $C$.
More columns can be affected when tiling assigns additional columns of $B$ to the same PE.

When $C$ is used as the streaming operand of the next GEMM (GEMM$_2$), the corrupted column $d$ streams horizontally through PE row $d$ and can affect the entire output matrix.
Because PE row $d$ contains the faulty PE itself, the same PE can corrupt column $d$ again, this time using already-corrupted operands, as indicated by the darker red.
This effect can be further amplified as GEMMs repeat.

\paragraph{Imprecise Hardware-to-Software Translation.}
Prior work has resorted to selecting random tensor positions as injection targets~\cite{pvf,yu_exploring_2025}, without deriving them from a fixed hardware fault site.
This procedure does not preserve the association between a defective PE and the computations assigned to it.

In \Cref{fig:localized_vs_random}(b), random placement injects the same number of errors at random elements of the GEMM$_1$ output, rather than into the column that the faulty PE would corrupt.
Each corrupted element is later used to compute its row of the GEMM$_2$ output, propagating the error along that row.
In GEMM$_2$, the injector samples new, unrelated locations, so the new errors need not reinforce the earlier ones.

Overall, random placement can disrupt the compounding effect between the faulty PE and its corrupted outputs.
Our evaluation shows that random placement can understate training damage for diagonal PE faults (\Cref{sec:eval:pinned}).

\begin{modelingrequirement}{2}
Faithful software-level error injection must capture the correlation between the hardware fault site and the tensor computations it affects.
\end{modelingrequirement}
We show later that capturing this correlation not only enables a more accurate study of training errors, but also inspires the design of a new, effective fault detection mechanism (\Cref{sec:eval:pinned,sec:fingerprint}).

\section{\frameworkname: High-Fidelity Software-Level Error Injection for ML Training on PE-Arrays}
\label{sec:endure}


We build \name{} to study intermittent faults during ML training on PE arrays, satisfying both modeling requirements of \cref{sec:motivation} without RTL simulation in the training loop.

\subsection{Input Specification}
The inputs to \name{} include three components.

The \emph{hardware specification} describes the $P_X \times P_Y$ PE array, its dataflow, and the gate-level netlist of the defective component, typically the PE's multiplier.

The \emph{fault specification} follows \cref{sec:faultmodel}: the defective PE $p^\star$, the fault site $s^\star$ within the component, the imposed logic value $v\in\{0,1\}$, and the activation profile $(\rho,L)$, specifying the active fraction
and mean burst length.


The \emph{application specification} is the training workload.
It determines each GEMM's shape $M \times K \times N$ in the forward and backward passes, and each GEMM is mapped onto the array by a loopnest that sets its tiling and loop order (\cref{sec:pearray_background}).


\subsection{High-level Workflow}
\begingroup
\renewcommand{\vincentdel}[1]{}
\name{} simulates ML training on a PE-array accelerator subject to an intermittent fault defined in \cref{sec:faultmodel}.
For each GEMM in the forward and backward passes, it follows the four-step workflow in \cref{fig:endure-workflow}.
Steps~1 and~2 identify the MACs executed on the defective PE while the fault is active.
Steps~3 and~4 compute their product errors and apply the resulting error matrix to the GEMM output.



\begin{figure*}[t]
    \centering
    \includegraphics[width=\linewidth]{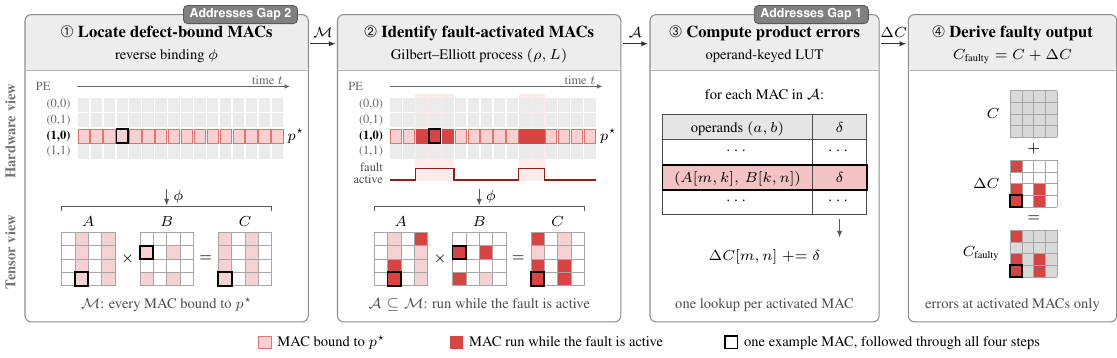}
    \caption{
    \emph{\name{} workflow} (headers): four steps, performed for every GEMM in the forward and backward passes of every training step.
    The example shows the workflow on a $2\times2$ weight-stationary PE array with a defect at $p^\star = (1,0)$ and two $k$- and two $n$-tiles (PEs flattened into rows).
    \emph{Hardware view} (top of each panel): each row is one PE and each column one logical time step, so each cell is one MAC executed by that PE at that time step.
    \emph{Tensor view} (bottom of each panel): the elements of $A$, $B$, and $C$ that these MACs read and update, obtained through the reverse binding $\phi$.
    }
    \label{fig:endure-workflow}
\end{figure*}

\paragraph{Step 1: Locate defect-bound MACs.}
Given a defect at site $s$ inside PE $p^\star$, the first step locates the MACs executed on that PE, which we call the \emph{defect-bound MACs} $\mathcal{M}$.
Each MAC is uniquely identified by its iteration-space coordinates $(m,k,n)$, so $\mathcal{M}$ is a set of such coordinates.

Which MACs execute on the defective PE depends on the dataflow and the tiling, both captured by the loopnest representation (\cref{sec:pearray_background}).
The loopnest defines a binding from each MAC $(m,k,n)$ to a PE $(x,y)$ and a logical time step $t$, i.e., the $t$-th MAC executed by that PE.
Fault injection requires the opposite direction.
We therefore construct a \emph{reverse binding} $\phi\colon ((x,y),t) \mapsto (m,k,n)$, which identifies the MAC that a PE executes at each time step.

\Cref{fig:endure-workflow} illustrates this step on a $2\times2$ weight-stationary PE array with a defect at $p^\star = (1,0)$.
The array computes a GEMM with $M=4$, $K=4$, and $N=4$, tiled into two tiles along the $K$ and $N$ dimensions.
The $M$ dimension is not tiled and streams through the array over time.
Light red cells mark the MACs bound to $p^\star$, solid red cells mark the MACs that run while the fault is active, and the black outline follows one example MAC through all four steps.
The grey tags mark the steps that close the two gaps: step~1 addresses Gap~2, and step~3 addresses Gap~1.
Here, $p^\star$ executes $16$ MACs, those with $k \in \{1,3\}$ and $n \in \{0,2\}$ for every $m$, which the reverse binding $\phi$ maps to two columns of $A$, four elements of $B$, and two columns of $C$.

For example, the MAC executed at time step $t=3$ (with time indexed from zero), outlined in bold, maps to $(m,k,n)=(3,1,0)$, meaning it multiplies $A[3,1]$ by $B[1,0]$ and contributes to $C[3,0]$.

\Cref{sec:reverse-binding} details how $\phi$ is derived from the loopnest.
Because $\phi$ depends only on the mapping, it is derived once offline and reused across training runs.
This step precisely captures the coupling between fault site and tensor computation and thus addresses Gap 2 in \Cref{sec:motivation}.

\paragraph{Step 2: Identify fault-activated MACs.}
A marginal defect manifests only under certain operating conditions, and then only for a fraction of the workload's execution time.
Thus, not every defect-bound MAC is affected.
Step 2 filters the defect-bound MACs $\mathcal{M}$ to a set of MACs whose execution happens while the intermittent fault is active.
We call this filtered set the \emph{fault-activated MACs}, denoted $\mathcal{A}$.

\name{} models activation with a Gilbert--Elliott process~\cite{gilbert1960,elliott1963}, in which the defective component alternates between a \emph{dormant} state, where it operates correctly, and an \emph{active} state, where the specified fault effect applies at the fault site. 
We set its transition probabilities to match the activation profile $(\rho, L)$ of \cref{sec:faultmodel}.
Step 2 keeps the MACs in $\mathcal{M}$ whose time step $t$ falls in an active period.
In the example of \cref{fig:endure-workflow}, the fault is active during two bursts spanning three and two invocations, respectively, so Step~2 discards 11 of the 16 defect-bound MACs, leaving 5 fault-activated MACs.

\paragraph{Step 3: Compute product errors.}
For each fault-activated MAC, Step 3 computes the product error $\delta$ that the defective component produces.
As discussed in \Cref{sec:motivation}, $\delta$ depends on both the operands and the fault behavior, so a naive way to compute $\delta$ is to simulate the defective netlist with those operands.
However, since a training step involves billions of MACs, conducting gate-level simulation for each fault-activated MAC is intractable.

We observe that a combinational multiplier retains no state across invocations. For a given fault site and fault effect, the multiplier therefore produces the same faulty output whenever it receives the same operands while the fault is active.
We can therefore characterize the defective component offline and construct an operand-keyed lookup table (LUT), instead of performing RTL simulation for each fault-activated MAC.
For each operand pair, the LUT stores the XOR of the fault-free and faulty output bits.

During training, Step 3 looks up each fault-activated MAC's pattern using its operands in $O(1)$ time and converts it into $\delta$.
These product errors are then accumulated into the \textit{output error matrix} $\Delta C$, i.e., $\Delta C[m,n] \mathrel{+}= \delta$.
In \Cref{fig:endure-workflow}, the five fault-activated MACs generate five lookups, whose errors populate the corresponding entries of $\Delta C$.

This step preserves the operand-dependent errors identified in Gap 1 (\Cref{sec:motivation}), while keeping software-level fault injection tractable by avoiding netlist simulation during training.

\paragraph{Step 4: Derive faulty output matrix.}
The final step adds the sparse output error matrix to the fault-free output matrix, yielding the faulty output matrix $C_{\mathrm{faulty}} = C + \Delta C$.
Training proceeds normally using $C_{\mathrm{faulty}}$.
Subsequent operations consume the corrupted values, and the errors propagate through the remaining forward pass, the backward pass, and the optimizer update.

\endgroup
\subsection{Locating Defect-Bound MACs via Reverse Binding}
\label{sec:reverse-binding}

We now present how to construct the reverse binding $\phi$ used in Step~1 to locate defect-bound MACs.
To locate these MACs, \name{} must identify the MAC executed by PE $(x,y)$ at each time step $t$.
\name{} derives this information from the loopnest describing the GEMM's mapping, in two steps. First, it recovers the loop indices from the PE coordinates and time step. It then combines those indices to obtain the MAC coordinates $(m,k,n)$.
\[
\underbrace{((x,y),t)}_{\text{PE, time step}}
\;\xrightarrow{\;\text{(a)}\;}\;
\underbrace{(m_1, m_2, k_1, k_2, n_1, n_2)}_{\text{loopnest indices}}
\;\xrightarrow{\;\text{(b)}\;}\;
\underbrace{(m,k,n)}_{\text{iteration space}}
\]
We illustrate both steps using the loopnest in \cref{fig:loopnest-ws}.


\begin{figure}[ht]
\begin{lstlisting}[style=loopnest]
for $n_2$ in [0 : $N_2$)
  for $k_2$ in [0 : $K_2$)
    for $m_2$ in [0 : $M_2$)
      parallel_for $m_1$ in [0 : $M_1$)  // $M_1=1$ for WS
        parallel_for $k_1$ in [0 : $K_1$)  // bound to row $x$
          parallel_for $n_1$ in [0 : $N_1$)  // bound to column $y$
            C[m,n] += A[m,k] $\mult$ B[k,n]
\end{lstlisting}
\caption{Loopnest for a GEMM on a weight-stationary PE array.
\texttt{for} loops are temporal and \textcolor{spatC}{\texttt{\textbf{parallel\_for}}} loops
bind iterations spatially to PEs.}
\label{fig:loopnest-ws}
\end{figure}


For the fully occupied weight-stationary array in \cref{fig:loopnest-ws}, the spatial tile sizes are $M_1=1$, $K_1=P_X$, and $N_1=P_Y$. The PE coordinates fix the indices within each tile: $m_1=0$, $k_1=x$, and $n_1=y$. The temporal loops index the tiles, with $M_2$, $K_2$, and $N_2$ tiles along the three dimensions.
Because $t$ counts their iterations with the innermost loop advancing fastest, $m_2 = t \bmod M_2$, $k_2 = \lfloor t/M_2 \rfloor \bmod K_2$, and $n_2 = \lfloor t/(M_2 K_2) \rfloor$.
Finally, we combine these indices into iteration-space coordinates by inverting the tiling ($m = m_2 M_1 + m_1$, and likewise for $k$ and $n$), which gives
\begin{equation}
\label{eq:phi-ws}
\phi_{\mathrm{WS}}((x,y),t) = (m_2,\; k_2 P_X + x,\; n_2 P_Y + y).
\end{equation}
Other dataflows bind a different pair of dimensions to the PE array and order the temporal loops differently, which changes only these assignments and divisors.


When a matrix dimension is not a multiple of the PE array size, the last tile does not fully occupy the array, leading to underutilization and complicating the reverse binding.
A simple solution is to extend each dimension to the smallest multiple of the array size that is no smaller than the matrix dimension, and to compute the binding on the padded GEMM.
During fault injection, \name{} skips the coordinates that fall outside the actual matrix.

\subsection{Computing Product Errors via Operand-Keyed LUT}
\label{sec:lut}
We now describe how \name{} builds an operand-keyed lookup table (LUT) offline so that Step 3 can compute product errors during training without RTL simulation.
Given the fault site $s^\ast$ and the imposed value $v$, the LUT maps a MAC's operands to its \emph{error pattern}, i.e., the XOR of the fault-free and faulty output bits, from which Step 3 derives the product error $\delta$.

We construct a full-key LUT for a BF16 multiplier. 
A BF16 operand has 1 sign bit, 8 exponent bits, and 7 mantissa bits.
The product's sign is computed by a single XOR of the operand signs, independently of the remaining output bits.
A fault in this sign computation therefore does not require a LUT and is handled separately.
The full-key scheme uses the two operands excluding their sign bits as the key, i.e., 30 bits.
The LUT stores one 16-bit error pattern (2 bytes) for each of its $2^{30}$ entries, for a total of 2\,GiB.
Constructing such a LUT takes a few CPU-minutes.

\section{Evaluation Methodology}
\label{sec:methodology}

We now describe the experimental setup we use to evaluate existing \detectors{} (\cref{sec:silentdeg}), the effect of fault-model fidelity (\cref{sec:fidelity}), and our proposed fingerprint detector (\cref{sec:fingerprint}).

For these evaluations, we implemented \name{} by adding a custom GEMM operator to a standard PyTorch training pipeline. The operator applies gate-level perturbations to BF16 products during training. We then ran training workloads with different defect sites and fault activation profiles.

\subsection{Experimental Setup}

\paragraph{Hardware specification.}
We model a $128{\times}128$ weight-stationary PE array (\cref{eq:phi-ws}) with BF16 multipliers.

\paragraph{Application specification.}
Our primary workload is a DeepSeek-V3-style MoE Transformer~\cite{deepseek} with 322M parameters, 12 layers, hidden dimension 768, and top-$2$ routing among 16 experts.
We also evaluate a 1.41B-parameter variant with 18 layers, hidden dimension 1024, and top-$2$ routing among 30 experts.
Both MoE models include one shared expert.
To assess whether the findings extend beyond MoE, we evaluate GPT-2~\cite{gpt2} (354M parameters, 24 layers, hidden dimension 1024, learned position embeddings) and a Llama-style decoder~\cite{llama} (283M parameters, 16 layers, hidden dimension 1024, rotary position embeddings, SwiGLU, and grouped-query attention with four key-value heads).



All four models are pre-trained from scratch on
TinyStories~\cite{tinystories} using a next-token prediction
objective, AdamW, a cosine learning-rate schedule with 10\%
warmup, and gradient clipping at 1.0.
The two MoE models and the Llama-style model share one training
regime: ${\approx}13.3$M tokens over 3{,}240 steps, with batch
size 16, sequence length 256, and learning rate $10^{-3}$.
GPT-2 trains for ${\approx}33.3$M tokens over 8{,}124 steps,
with the same batch size and sequence length and a learning
rate of $3{\times}10^{-4}$.

\paragraph{Fault specification.}
We trained each of the four models once under each of the same 320 fault configurations, for a total of 1{,}280 fault-injected training runs. 
In each of these runs, we modeled a single defective gate in the multiplier of one PE.
We select 10 of the 1{,}090 characterized multiplier fault sites to cover the main ways a fault corrupts a product: scaling it by $2^{\pm4}$ or $2^{\pm8}$, flipping its sign, or reducing its magnitude by $2^{-64}$.
We combine these sites with eight intermittency rates $\rho \in \{0.1\%, 1\%, 2\%, 5\%, 10\%, 20\%, 50\%, 100\%\}$ and four (defective PE, seed) pairs, giving $10 \times 8 \times 4 = 320$ fault configurations per model.
The seed fixes the defective PE's array position; the gate value $v\in\{0,1\}$ is drawn with equal probability at each active invocation, and $L=1$.

We inject into all forward- and backward-pass GEMMs, including
attention and, for the MoE models, the router and expert FFNs.
All runs use fixed seeds and a deterministic data order.
Every faulty run shares its seed and data order with its
fault-free baseline.

\subsection{Metrics and Detector Calibration}

We evaluate model quality by validation perplexity (PPL, lower is better): the exponential of the mean token-level cross-entropy on  1{,}107 held-out sequences of 256 tokens, measured with injection disabled.
We report final PPL and its relative increase over the fault-free baseline ($\Delta$PPL\%) as our degradation metric.

We test how often training-anomaly detectors flag runs in which intermittent faults degrade final model quality.
Every \detector{} of \cref{sec:detectors_background} monitors a training signal $\trainingsignalsymbol$ and flags a run when $\trainingsignalsymbol$ crosses a threshold $\thresholdsymbol$. 
\Detectors{} assume that some setting of $\thresholdsymbol$ catches every damaged run while minimizing fault-free false positives, and derive this $\thresholdsymbol{}$ empirically or mathematically.

For each monitored signal, we set the detection threshold to the largest value observed across all training steps in the fault-free pool.
We flag a run if its signal exceeds this threshold.
The \emph{fault-free pool} consists of 4 baseline seeds and 18 mis-tuned runs for the 322M DeepSeek-V3, including configurations with higher learning rates, smaller or larger batches, or disabled or tightened gradient clipping.
Each run ends within $+100\%$ of the baseline perplexity; other models use pools built the same way.
We include mis-tuned configurations so that the thresholds account for variation in fault-free training beyond one well-tuned setup.
We exclude runs that more than double the baseline perplexity to avoid loosening the thresholds with severely degraded training.


\subsection{Outcome Regimes}
\label{sec:phenomenon}

We classify each fault-injected run along two axes: model damage and detection.

The first axis compares final validation PPL with the paired fault-free baseline.
A run is \emph{damaged} if its final PPL exceeds the baseline by more than 10\%, and \emph{undamaged} otherwise.
Runs that diverge to NaN/INF are also classified as damaged.
We use the 10\% threshold to focus on substantial degradation in model quality.

The second axis records whether the run is detected.
A run is \emph{detected} if any signal monitored by the studied \detectors{} exceeds its threshold at any training step, or if non-finite values (NaN/INF) occur.
We additionally count runs with final PPL more than 100\% above the paired fault-free baseline as detected, assuming a practitioner would recognize this degradation as unacceptable.
A run meeting none of these criteria is \emph{undetected}.

These axes yield four outcomes: \textbf{undamaged and undetected},
\textbf{undamaged but detected}, \textbf{damaged and detected},
and \textbf{damaged but undetected}.
The last group suffers substantial model damage without
triggering the studied \detectors{}.
These classifications record detection at any point during training; detection may occur after substantial damage accumulates.
\section{Detection Gaps in Training-Anomaly Detectors}
\label{sec:silentdeg}

We evaluate whether prior \detectors{} identify damaging intermittent faults early enough to protect model quality.
These detectors rely on the premise that harmful faults produce detectable anomalies in monitored training signals.

Our campaigns reveal two detection gaps.
First, some runs are \emph{damaged but undetected}: their final validation perplexity exceeds the damage threshold, yet no evaluated \detector{} flags them.
Lowering detector thresholds to catch these runs also flags fault-free training.
Second, other runs are detected only after substantial model damage has accumulated.
We test whether these runs recover when training continues on healthy hardware from the state at the first alarm.

Unless otherwise noted, examples in this section come from the 322M DeepSeek-V3 campaigns.
We also examine whether these findings extend to the other models.


\subsection{Damaged but Undetected Runs}
\label{sec:detectfail}

\begin{figure}[t]
  \centering
  \includegraphics[width=0.95\linewidth]{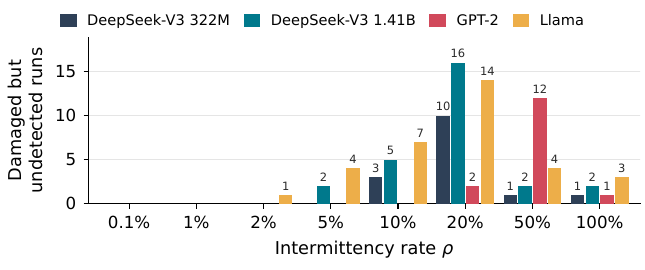}
  \caption{
  Damaged but undetected runs by model and intermittency rate.
  Across the four models, 90 of 467 damaged runs (19.3\%)
  remain undetected.
  These cases span intermittency rates from $2\%$ to $100\%$.
  }
  \label{fig:silent_models}
\end{figure}

We observe damaged but undetected runs in all four models.
\Cref{fig:silent_models} summarizes these cases across models, using detection thresholds calibrated separately for each model.
We find 15 damaged but undetected runs on the 322M DeepSeek-V3 ($+10\%$ to $+17\%$ PPL increase), 27 on the 1.41B MoE
($+10\%$ to $+68\%$), 15 on GPT-2 ($+10\%$ to $+36\%$), and 33 on Llama ($+10\%$ to $+77\%$).
Together, these account for 90 of the 467 damaged runs (19.3\%).
Two runs exceeded 100\% PPL degradation without a detector alarm and are counted as practitioner-detected.

Damaged but undetected runs occur across the evaluated model scales and both dense and MoE architectures, at intermittency rates from $2\%$ to $100\%$, including permanent faults.
These counts depend on the selected fault sites and configuration grid (\cref{sec:methodology}); they do not estimate how often a hardware defect damages training or escapes detection.

\observation{1}{
Intermittent faults can harm ML training without exhibiting anomalies that \detectors{} rely on.
}



\subsection{Late Detection}
\label{sec:latedetection}

Even when \detectors{} flag a faulty run, substantial model damage may have accumulated before the first alarm.
We examine detection timing and whether continuing on healthy hardware restores model quality.

\begin{figure}[t]
  \centering
  \includegraphics[width=0.95\linewidth]{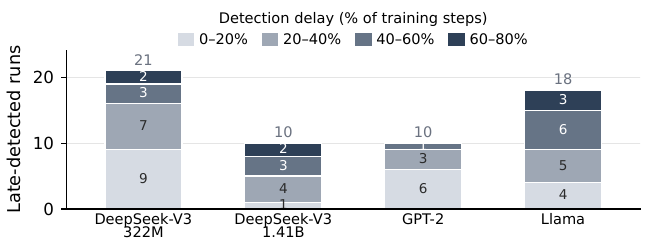}
  \caption{
  Late-detected runs grouped by the delay from PPL degradation first exceeding $+10\%$ to the first detector flag, expressed as a percentage of total training steps.
  }
  \label{fig:late_detection}
\end{figure}

For the late-detection analysis, we examine 375 runs across all four models that are eventually flagged and locate the first step at which any detection signal fires.
We measure pre-flag damage using the increase in validation perplexity at the last evaluation preceding that flag, relative to the same-seed fault-free baseline.
In 59 of the 375 flagged runs (15.7\%), the model is already more than 10\% worse before the first flag, with median damage of $+45\%$ and a maximum of $+208\%$.
\Cref{fig:late_detection} groups the 59 late-detected runs by the delay between the $+10\%$ damage crossing and the first detector flag, expressed as a percentage of total training steps.
Detection lags the crossing by a median of 26\% of training, ranging from 8\% to 77\%; 20 of the 59 runs are flagged more than 40\% of training after the crossing.
Detection is also sparse: 27 of the 59 runs are flagged on at most ten steps over the entire run, providing few opportunities to trigger recovery.

\paragraph{Continuing Training on Healthy Hardware.}
To test whether moving training to healthy hardware at the first flag restores model quality, we rerun all 59 late-detected cases, stop injecting errors at each run's original first flag, and continue from the current model and optimizer state for the remainder of the original training budget.
All 59 runs finish more than 10\% worse than their fault-free baselines (median $+36\%$, range $+10.7\%$ to $+222\%$).
They retain a median of 70\% of the final damage in corresponding runs with continued error injection.
Although 43 runs improve relative to their pre-flag damage, none recovers to within 10\% of its baseline.
Recovery must address accumulated model damage as well as the defective hardware.

An operator could instead restart on healthy hardware from an earlier checkpoint. Choosing that checkpoint is difficult: the first flag can arrive many steps after the first corrupted update (\cref{fig:late_detection}), and some damaged runs are never flagged. We do not evaluate checkpoint selection or restart.


\observation{2}{
Intermittent faults can damage models before detection; continuing on healthy hardware may not restore baseline quality within the original training budget.
}

\subsection{The Detection-Threshold Dilemma}

We examine whether increasing detector sensitivity can identify
damaged but undetected runs without flagging fault-free training.
We compare the signals of 15 such runs from 322M DeepSeek-V3
with its fault-free pool of 22 runs.
The gradient-bound and update-magnitude sensitivity sweeps
include all damaged runs to measure overall detection coverage.

\paragraph{Loss Spikes Do Not Appear.}
He and Li~\cite{10173972} monitor training-loss spikes to detect faults.
We denote by $\sigma$ the per-step loss noise, measured as the standard deviation of the loss residual about its 50-step moving average, and flag excursions above a calibrated $\sigma$-dependent threshold.
The damaged but undetected runs and the fault-free runs have similar noise levels, with $\sigma \approx 0.10$.
The largest spikes in the undetected runs range from $3.1$--$3.8\sigma$, compared with up to $3.7\sigma$ in clean baselines and $4.2\sigma$ in mis-tuned fault-free runs.
Changing the window does not resolve this overlap: we sweep moving-average lengths from 2 to 200 steps, and no damaged but undetected run exceeds its calibrated detection threshold at any window length.

\begin{figure}[t]
  \centering
  \includegraphics[width=0.95\linewidth]{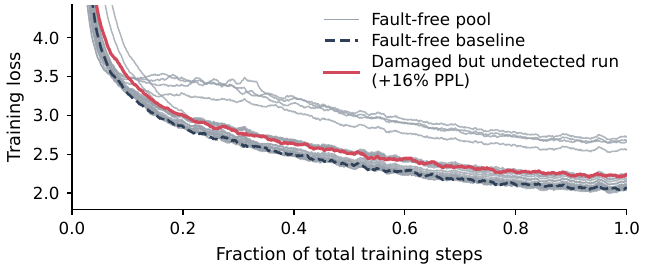}
  \caption{Training loss of a representative damaged but undetected run ($+16\%$ final PPL) and the fault-free pool for the 322M DeepSeek-V3.}
  \label{fig:silent_vs_badhp}
\end{figure}

The faults instead shift the loss curves upward while leaving
them smooth.
\Cref{fig:silent_vs_badhp} illustrates how these curves resemble those of mis-tuned fault-free runs.
He and Li's detector targets permanent faults introduced mid-training; our defects are present from step~0 and manifest intermittently.

\paragraph{Bound Checks Miss Some Damaged Runs.}
Optimizer-state checks~\cite{understandingtraining} flag values that exceed a configured threshold.
Gradient clipping can limit fault-inflated gradients before they enter the optimizer state, reducing the anomalies these checks monitor.

\begin{figure}[t]
  \centering
  \includegraphics[width=0.95\linewidth]{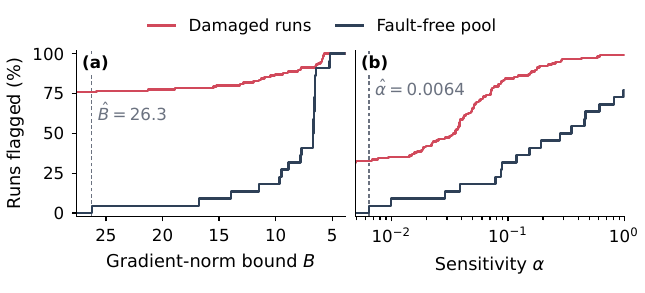}
  \caption{Fraction of damaged and fault-free 322M DeepSeek-V3 runs flagged as (a) the pre-clip gradient-norm bound $B$ and (b) update-magnitude sensitivity $\alpha$ vary. Markers identify the most sensitive settings with no false positives.}
\label{fig:detector_sensitivity_combined}
\end{figure}

Checking the \emph{pre-clip} gradient norm avoids this clipping effect, but still leaves some damaged runs undetected.
For damaged but undetected runs, the median peak norm is $6.5$, close to $6.7$ in the fault-free pool.
\Cref{fig:detector_sensitivity_combined}(a) sweeps the bound $B$ across all damaged runs and the fault-free pool.
The smallest bound with no fault-free false positives ($\hat{B}=26.3$) leaves some damaged runs undetected.
Lowering $B$ detects more damaged runs but also flags fault-free runs.

\paragraph{Update Magnitudes Stay Normal.}
Altenbernd et al.~\cite{tuberlin} monitor changes in the magnitude of the optimizer update.
AdamW's division by $\sqrt{v_t}+\epsilon$ (\cref{eq:adamw-update}) can attenuate the effect of large gradients on these updates.
Peak updates in damaged but undetected runs (median $6.50{\times}10^{-3}$) are no larger than those in the fault-free pool (median $7.84{\times}10^{-3}$).

The detector's threshold $\thresholdsymbol{}$ depends on sensitivity $\alpha$ and a baseline parameter $\mu$, calibrated during warmup.
Larger $\alpha$ increases sensitivity; the authors recommend $\alpha=0.05$.
Because the defect is present from training step~0, the warmup calibration can itself include fault-affected updates.
\Cref{fig:detector_sensitivity_combined}(b) sweeps $\alpha$ across all damaged runs and the fault-free pool.
At the most sensitive setting without fault-free false positives, $\hat{\alpha}$, some damaged runs remain undetected.
Increasing $\alpha$ detects more damaged runs but introduces false alarms.
No setting detects every damaged run while accepting all fault-free runs.
\section{Impact of Fault-Model Fidelity}
\label{sec:fidelity}


We quantify how preserving operand dependence and hardware mapping affects predictions of model damage and detection.
Using \name{} as the reference, we simplify each property separately while holding the remaining injection settings fixed.
These comparisons evaluate the fidelity contributed by operand-keyed lookup tables and reverse binding.

\subsection{Operand-Keyed LUT vs.\ Operand-Agnostic Sampling}
\label{sec:eval:values}

Our main comparison considers two representations of the same multiplier faults while retaining their hardware mapping and activation settings.
The \emph{operand-keyed LUT} reproduces the defective netlist's output for the current operands and imposed gate value, providing the reference for error values.
\emph{Operand-agnostic sampling} instead draws an error pattern from the site's distribution independently of the current operands, following the approximation in~\cite{llmprism}.

\begin{figure}[t]
  \centering
  \includegraphics[width=0.95\linewidth]{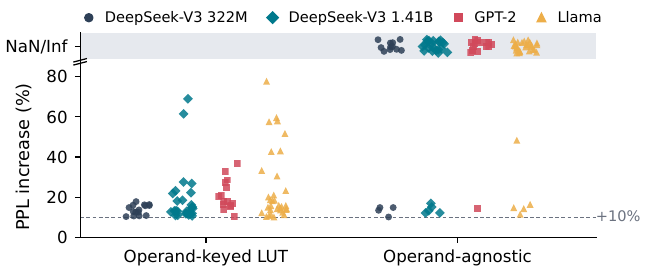}
  \caption{
  PPL increase for 90 runs that are damaged but undetected under \name{}'s full operand-keyed LUT.
  We compare the operand-keyed LUT with operand-agnostic sampling~\cite{llmprism}.
  The dashed line marks the $+10\%$ damage threshold.
  }
  \label{fig:injection_compare}
\end{figure}

\Cref{fig:injection_compare} reports outcomes for 90 runs that are damaged but undetected under the reference.
Operand-agnostic sampling makes 75 of these runs diverge to NaN.
For these cases, sampling therefore changes the predicted outcome from damaged but undetected to divergent and detected, making existing \detectors{} appear more effective than under the netlist-derived reference.




This discrepancy arises because \name{} looks up the error pattern the fault produces for the current operands. Operand-agnostic sampling, in contrast,  might apply a pattern produced by other operands. However, flipping the same bits in a different product can produce a much larger error or a non-finite value (\Cref{sec:errors}).





\observation{3}{
Operand-agnostic sampling can turn damaged but undetected
runs into divergent, detected runs.
}

\subsection{Hardware-Mapped Placement vs.\ Random Placement}
\label{sec:eval:pinned}

We next isolate error placement while keeping fault configurations and activation parameters fixed.
\emph{Hardware-mapped placement} uses reverse binding to locate the output position computed by the defective PE; \emph{random placement} adds each product error at a uniformly random position in the same output tensor.

\begin{figure}[t]
  \centering
  \includegraphics[width=0.95\linewidth]{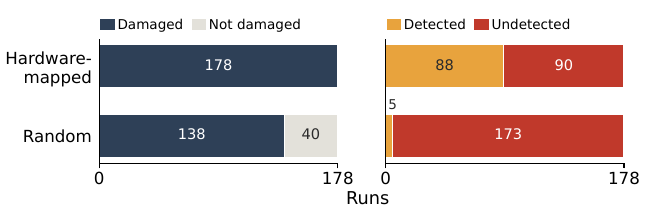}
  \caption{Outcomes of 178 runs damaged under hardware-mapped
  placement. Random placement leaves 138 damaged runs (left),
  while flagged runs fall from 88 to 5 (right).}
  \label{fig:pinned_vs_random}
\end{figure}

We compare 178 runs damaged under hardware-mapped placement: 90 undetected and 88 detected, with the latter restricted to at most $+100\%$ validation-PPL degradation.
Random placement flags only five runs (\cref{fig:pinned_vs_random}).
Of the 88 detected runs, 63 remain damaged but become undetected, so reduced detection does not merely reflect reduced damage.


For these 88 runs, the median detector signal falls from $7.4\times$ its threshold to $0.8\times$.
Static binding repeatedly exposes the same tensor coordinates, which can produce persistent gradient and optimizer-state outliers.
Random placement spreads the errors across coordinates, weakening these signals even when substantial damage remains.


Placement changes mean damage in both directions across models.
Eighteen of the 90 originally undetected runs fall below the $+10\%$ threshold under random placement.
Separate diagonal-PE experiments show larger differences.
Hardware-mapped median damage is $+95\%$ on the 322M DeepSeek-V3, $+146\%$ on the 1.41B DeepSeek-V3, $+698\%$ on GPT-2, and $+318\%$ on Llama, whereas corresponding random-placement runs fall between $+4\%$ and $+30\%$.
Random placement weakens the repeated exposure of corrupted values to the defective PE, reducing diagonal damage amplification.



\observation{4}{
Random error placement can understate damage amplification
and make detected damaging faults appear undetected.
}

\section{Fingerprint Detection of Intermittent Faults}
\label{sec:fingerprint}

Under static binding, a defective PE can repeatedly perturb the same periodically spaced rows or columns of weight gradients (\cref{sec:eval:pinned}).
Individual values may remain within fault-free bounds, and their contribution can be diluted in a tensor-wide norm.
Grouping these coordinates combines their contributions, exposing an imbalance that existing \detectors{} do not explicitly monitor.
We detect this \emph{fault fingerprint} using AdamW's second-moment estimates.

\paragraph{Detector.}
For each two-dimensional weight tensor, we sum all second-moment entries in rows whose indices share the same remainder modulo 128, producing 128 bins.
We repeat this process for columns.
Grouping these periodic coordinates combines recurring perturbations associated with the same PE row or column, making their concentration more apparent than in a tensor-wide norm.

AdamW's second moment averages squared gradients over training steps.
This smooths temporary fluctuations while retaining persistent imbalances across bins.
Squaring prevents cancellation between gradients of opposite signs, allowing the detector to combine contributions across steps without maintaining an additional temporal statistic.

The \emph{fingerprint ratio} is the ratio of the square roots of the largest and median bin sums.
Comparing bins within the same tensor normalizes for their overall scale, so the statistic measures relative concentration rather than absolute gradient magnitude.
We take the largest ratio across both axes and all tensors.
The bins are determined by the hardware binding; the detector does not evaluate reverse binding at runtime.

Every 10 steps, we raise an alarm if the ratio exceeds $1.5\times$ its maximum in the fault-free pool used to
calibrate the existing \detectors{}.
The largest bin identifies a candidate row or column of the defective PE.

Note that the fingerprint relies on static binding: mappings that move computations across PEs can distribute errors across residue classes and weaken the signal.

\paragraph{Evaluation.}
Across the four models, the fingerprint detector flags 85 of 90 damaged but undetected runs, all missed by the existing \detectors{}.
It raises no false alarms on the fault-free calibration pool.
Most alarms (71 of 85) occur at the first check, after 10 steps.
At the first alarm, the largest bin matches the defective PE's row or column in 79 of the 85 detected cases, providing fault localization.

\section{Related Work}
\label{sec:related}

Prior work has studied transient faults and bit flips during inference in CNNs and Transformer architectures~\cite{li-understanding,li2024yes,10301253,alberta,liu2026rotatedrobustness}.
Our focus is on how recurring gate-level errors affect optimization and final model quality during training.

Ma et al.~\cite{ma_understanding} studied LLM training on known-faulty hardware, providing evidence of how real corruptions affect training trajectories.
Yu et al.~\cite{yu_exploring_2025} used fault injection to characterize transient-error behavior during LLM training.
\name{} complements these studies with controlled campaigns over explicitly specified gate-level defects and their intermittent manifestations.

Hardware-informed studies also demonstrate limitations of single-bit-flip models.
LLM-PRISM~\cite{llmprism} samples RTL-derived GPU error patterns independently of current operands during training.
Tung et al.~\cite{anatomysdcs} identify multi-bit errors and spatial correlations in gate-level GPU faults.
\name{} uses operand-keyed LUTs and execution mappings to determine product errors and affected tensor coordinates.
\section{Conclusion}\label{sec:conclusion}

We presented \name{}, a framework for high-fidelity software injection of gate-level intermittent faults during ML training.
Using \name{}, we showed that intermittent faults can damage training without triggering existing training-anomaly detectors, or trigger them only after substantial damage, and that simplified injection models misjudge both damage and detectability.
Finally, we showed that the spatial patterns preserved by hardware mapping enable a fingerprint detector that identifies most of these missed faults and localizes them.


\bibliographystyle{IEEEtranS}
\bibliography{refs/related_work,refs/references}

\end{document}